\documentclass[aps,10pt,twocolumn,prl,superscriptaddress]{revtex4-2} 

\usepackage[T1]{fontenc}

\usepackage{amsmath,amsfonts,bm,amssymb}
\usepackage{graphicx}  
\usepackage{color}
\usepackage{lmodern}
\usepackage{extarrows}
\usepackage{empheq}
\usepackage{tensor}

\usepackage{amsthm}
\theoremstyle{definition}
\newtheorem{theorem}{Theorem}
\theoremstyle{remark}

\newcommand{\ud}{{\mathrm d}}

\newcommand{\la}{\langle}
\newcommand{\ra}{\rangle}

\newcommand{\be}{\begin{equation}}
\newcommand{\ee}{\end{equation}}
\newcommand{\bsube}{\begin{subequations}}
\newcommand{\esube}{\end{subequations}}

\newcommand{\RN}[1]{%
  \textup{\uppercase\expandafter{\romannumeral#1}}%
}

\allowdisplaybreaks[1]

\definecolor{darkblue}{RGB}{0, 56, 102}

\usepackage{hyperref}  
\hypersetup{pdftitle={Statistical Equivalence and Algebraic Rigidity of Quantum Systems},
	colorlinks=true,
	allcolors=black,
	pdfstartview=Fit,
	breaklinks=true
}

\newcommand{\rot}{\mathcal R}

\newcommand{\tp}{\mathsf T}
\DeclareMathOperator{\Tr}{Tr}

\begin{document}

\title{
Algebraic Rigidity and Statistical Equivalence of Quantum Systems
}

\author{Yu Su}
\email{suyupilemao@mail.ustc.edu.cn}
\affiliation{  
 Department of Physics, University of Science and Technology of China, Hefei, Anhui 230026, China}

\author{Yao Wang}
\affiliation{  
Hefei National Research Center for Physical Sciences at the Microscale, University of Science and Technology of China, Hefei, Anhui 230026, China}

\date{\today}

\begin{abstract}
Within the group-theoretical formulation of quantum mechanics, we establish the algebraic rigidity of quantum characteristic functions and investigate the statistical equivalence of quantum systems. A quantum characteristic function is determined by the density operator and a representation of the Lie algebra of the underlying observables. Here, we address the inverse problem and show that the characteristic function uniquely determines the Lie algebra up to isomorphism, without prior knowledge of either the density operator or the observables. We further characterize all statistically equivalent realizations in terms of unitary transformations and partial transpositions, subject to the positivity of the density operator. Our results apply to compact semisimple Lie algebras in faithful irreducible representations and extend, with additional qualifications, to their direct products with the Heisenberg algebra.
\end{abstract}
\maketitle

A classical probability distribution is uniquely determined by its Fourier transform, the characteristic function. For a quantum particle, the Fourier transform of the Wigner function plays a similar role for position and momentum~\cite{Wigner,Moyal}. Gu~\cite{Gu} extended this description to other observables, including spin, by using the group of transformations they generate. For a quantum system with density operator $\hat\rho$, the quantum characteristic function is defined as 
\begin{align} \label{pull}
  \varphi(\xi) \equiv \Tr[\hat\rho e^{i\hat X(\xi)}],\quad \text{with}\ \hat X(\xi)\equiv\sum_{j=1}^n \xi_j\hat x_j.
\end{align}
Here $\{\hat x_1,\cdots,\hat x_n\}$ are Hermitian operators and $\xi\equiv (\xi_1,\ldots,\xi_n)$ is a $n$-component real vector. Experimentally, for fixed $\xi$, the function of one variable $\varphi(t\xi)$ is the Fourier transform of the outcome measured distribution of observable $\hat X(\xi)$~\cite{SW}.

In Gu's group-theoretical formalism, $e^{i\hat X(\xi)}$ is the unitary representation $\hat U(g)$ of an element $g$ of the quantum group. For a compact connected Lie group $G$ acting irreducibly on a $d$-dimensional Hilbert space, Gu shows that the density operator can be reconstructed from the characteristic function, namely~\cite{Gu}
\begin{equation}
 \hat\rho
 =  d\int_{\Omega}\ud^n\xi\,w_G(\xi)\,\varphi(\xi)\,e^{-i\hat X(\xi)} .
 \label{gu}
\end{equation}
The integral is over the domain $\Omega$ which covers every group element once, and $w_G(\xi)\,\ud^n\xi$ is the normalized Haar measure $\ud\mu(g)$. As in quantum tomography~\cite{Vogel,Cassinelli}, one must know the operators to evaluate this integral. The group law also enters through the measure.

What if we know only $\varphi(\xi)$? Can we infer the commutators of the unknown observables, the dimension of the matrices, and the state itself? The difficulty is that the measurement experiment never compares two orders of operations~\cite{BY}. For example, in a finite system the second derivatives give $\partial_j\partial_k\varphi(0) = -\langle\hat x_j\hat x_k+\hat x_k\hat x_j\rangle/2$
with $\partial_j \equiv \partial/\partial\xi_j$ and $\la(\cdot)\ra \equiv \Tr[(\cdot)\hat\rho]$. It seems that no commutator can be extracted from the symmetrized moments. 


In this work, we show how the dependence of the quantum characteristic function on $\xi$ reveals the commutators. The key is to identify continuous linear transformations of $\xi$ that preserve the eigenvalues of $\hat X(\xi)$ while allowing their probabilities to vary. When the observables form a basis of a compact semisimple Lie algebra and act irreducibly, the generators of these transformations reproduce the original Lie algebra up to isomorphism. Possible choices of the commutators may differ by a sign. We return to Gu's inversion formula to determine which sign choices yield a physical density operator and examine how canonical variables or restrictions on the available measurements affect reconstruction.

\emph{Algebraic rigidity theorem.---}We first consider a finite-dimensional system. Assume that the $\hat x_j$ are linearly independent and that their commutators close,
\begin{equation}
 [\hat x_j,\hat x_k]=i\sum_\ell f_{jk}^{\ell}\hat x_\ell .
 \label{comm}
\end{equation}
The real numbers $f_{jk}^{\ell}$ specify the Lie algebra. We consider compact semisimple algebras. Physically, the generators can be grouped, after a change of basis, into mutually commuting sets called simple factors. Each factor is noncommutative and cannot be split further into independent commuting algebras. We assume irreducibility, meaning that the observables have no common invariant subspace other than zero and the full Hilbert space.

\begin{theorem}[Algebraic rigidity]\label{th:algebra}
Under these assumptions, exact knowledge of $\varphi(\xi)$ in a neighborhood of $\xi=0$ for any one state determines the Lie algebra up to isomorphism. 
\end{theorem}

To see how the algebra enters the data, resolve the characteristic function into spectral decomposition,
\begin{equation}
 \varphi(t\xi) = \sum_\mu p_\mu(\xi)e^{it\lambda_\mu(\xi)} .
 \label{lines}
\end{equation}
The distinct eigenvalues $\{\lambda_\mu\}$ of $\hat X(\xi)$ give the line positions. The probabilities $\{p_\mu\}$ give their intensities. Since exponential functions with distinct frequencies are linearly independent on any open interval, exact knowledge of $\varphi(t\xi)$ in an arbitrarily small neighborhood of $t=0$ uniquely determines all eigenvalues with nonzero measurement probabilities, together with their corresponding probabilities. 

However, measuring along one direction may miss some eigenvalues. For example, a spin-1 particle in the state $|J_z = 0\rangle$ has zero probability of measuring $\pm1$ along the $z$ axis. The missing lines are invisible in the data. But tilt the axis by a small angle $\theta$. The eigenvalues remain $0,\pm1$, but the two other lines now each have weight $\sin^2\theta/2$.

This observation extends to any state. Unitary rotations generated by the $\hat x_j$ preserve all eigenvalues and, by Eq.~(\ref{comm}), keep the rotated observable within the measured family. Let $\hat P$ project onto a level of degeneracy $q$. Averaging its probability over these rotations gives
\begin{equation}
 \int_G\Tr[\hat\rho\,\hat U(g)\hat P \hat U^\dagger(g)]\,\ud\mu(g)= \frac{q}{d} >0.
 \label{average}
\end{equation}
The averaged projector commutes with every rotation. Irreducibility makes it proportional to the identity, and its trace fixes the factor $q/d$. The probability is therefore positive somewhere. It is analytic on the connected group, so it cannot vanish throughout a neighborhood of the identity. Thus, an eigenvalue with zero measurement probability at $\xi$ can always be observed with nonzero probability at some $\xi'$ arbitrarily close to $\xi$. Conversely, since the eigenvalues of $\hat X(\xi)$ depend continuously on $\xi$, any limit of observed eigenvalues as $\xi'\to\xi$ must be an eigenvalue of $\hat X(\xi)$. Together, these two properties allow us to recover the complete set of distinct eigenvalues of $\hat X(\xi)$ for any quantum state, including a pure state. We can thus recover all eigenvalues $\{\lambda_\mu\}$ without assuming that $\hat \rho$ has full rank.

\emph{From spectra to commutators.---}Having recovered the eigenvalues of $\hat X(\xi)$ for every $\xi$, we now ask how their dependence on $\xi$ encodes the commutation relations of the observables. Consider, for example, a spin-$j$ particle with $\hat X(\bm\xi)=\bm\xi\cdot\hat{\boldsymbol J}$. Its eigenvalues are $\lambda_m(\bm\xi)=m|\bm\xi|$, where $m=-j,\ldots,j$. Consequently, any rotation of $\bm\xi$ preserves the entire spectrum, although the corresponding measurement probabilities may change. Conversely, every linear transformation continuously connected to the identity that preserves the spectrum for all $\xi$ must be a rotation. This example suggests that the Lie algebra of the observables can be recovered by identifying the continuous linear transformations of $\xi$ that preserve the spectrum of $\hat X(\xi)$.

For a general system, consider a continuous linear transformation $\xi\mapsto e^{s\mathsf A}\xi$, where $\mathsf A$ is a real $n\times n$ matrix and $s$ is a real parameter. We denote by $\rot$ the set of all generators $\mathsf A$ that preserve the spectrum of $\hat X(\xi)$ for every $\xi$. To determine $\rot$, we consider an infinitesimal transformation $\xi\mapsto\xi+s\mathsf A\xi$. Wherever the eigenvalues are differentiable, spectral invariance requires
\begin{equation}
 \left.\frac{\ud}{\ud s}\lambda_\mu(e^{s\mathsf A}\xi)\right|_{s=0}
 =\sum_{j,k=1}^n\frac{\partial\lambda_\mu(\xi)}{\partial\xi_j}\xi_k \mathsf A_{jk}=0.
 \label{grad}
\end{equation}
Since the eigenvalues and their derivatives are determined by the characteristic function, Eq.~(\ref{grad}) provides a homogeneous linear equation for the unknown matrix elements $\mathsf A_{jk}$. By evaluating this equation for different eigenvalues and measurement directions, we can reconstruct $\rot$ using standard linear algebra. As shown in the Supplementary Materials (SM)~\cite{SM}, a finite number of measurement directions suffices to reconstruct $\rot$. 

To understand the physical origin of these spectrum-preserving transformations, consider the unitary transformation generated by one of the observables $\hat x_j$. Using the commutation relations in Eq.~(\ref{comm}), we obtain
\begin{align}\label{adjoint}
	\frac{\ud}{\ud s}\left[e^{-is\hat x_j}\hat X(\xi)e^{is\hat x_j}\right]\bigg|_{s=0} &= -i[\hat x_j,\hat X(\xi)] \notag\\
	&= \sum_{\ell,k} f_{jk}^{\ell}\xi_k\hat x_\ell \equiv \hat X(\mathsf A_j\xi),
\end{align}
where $(\mathsf A_j)_{\ell k}\equiv f_{jk}^{\ell}$. Integrating the corresponding equation of motion gives
\begin{equation}
 e^{-is\hat x_j}\hat X(\xi)e^{is\hat x_j}
 =\hat X(e^{s\mathsf A_j}\xi).
 \label{adjointfinite}
\end{equation}
Thus, a unitary transformation in Hilbert space induces a linear transformation of the coefficients $\xi$, whose generator is determined by the structure constants of the Lie algebra. Since unitary transformations preserve eigenvalues, every $\mathsf A_j$ belongs to $\rot$.

We now prove the converse, namely, that every $\mathsf A_j\in\rot$ is generated by a linear combination of the original observables. Since the transformation $\xi\mapsto e^{s\mathsf A}\xi$ preserves all eigenvalues, the spectral decomposition takes the form
\begin{equation}
 \hat X(e^{s\mathsf A}\xi)=\sum_\mu\lambda_\mu\hat P_\mu(s),
\end{equation}
where only the spectral projectors $\hat P_\mu(s)$ depend on $s$. Differentiating the eigenvalue equation $\hat X(e^{s\mathsf A}\xi)\hat P_\mu(s)=\lambda_\mu\hat P_\mu(s)$ with respect to $s$ and projecting onto the same eigenspace at $s=0$, we obtain
\begin{equation}
 \hat P_\mu(0)\hat X(\mathsf A\xi)\hat P_\mu(0)=0.
 \label{diagonal}
\end{equation}
Thus, $\hat X(\mathsf A\xi)$ has vanishing matrix elements within each eigenspace of $\hat X(\xi)$.
Equation~(\ref{diagonal}) implies that $\hat X(\mathsf A\xi)$ can be expressed as a commutator. Indeed, defining
\begin{equation}
 \hat Y_\xi=i\sum_{\mu\ne\nu}
 \frac{\hat P_\mu(0)\hat X(\mathsf A\xi)\hat P_\nu(0)}
 {\lambda_\nu-\lambda_\mu},
\end{equation}
one readily verifies that
\begin{equation}
 \hat X(\mathsf A\xi)=-i[\hat Y_\xi,\hat X(\xi)].
 \label{local}
\end{equation}
Furthermore, closure under commutation ensures that projecting $\hat Y_\xi$ onto the real linear span of the original observables leaves Eq.~(\ref{local}) unchanged~\cite{SM}. We may therefore choose $\hat Y_\xi=\sum_j\eta_j(\xi)\hat x_j$. The remaining question is whether a single generator can account for the transformation at every $\xi$. For a semisimple Lie algebra, a theorem of Dixmier~\cite{Dixmier,Panyushev} guarantees that, owing to the linearity of $\mathsf A\xi$ in $\xi$, one can choose $\hat Y_\xi=\hat Y=\sum_j\eta_j\hat x_j$ with coefficients $\eta_j$ independent of $\xi$~\cite{SM}. Comparing Eqs.~(\ref{adjoint}) and (\ref{local}), we obtain $\mathsf A=\sum_j\eta_j \mathsf A_j$, and hence
\begin{equation}
 \rot=\operatorname{span}_{\mathbb R}\{\mathsf A_1,\ldots,\mathsf A_n\}.
 \label{rotspan}
\end{equation}

The matrices $\{\mathsf A_j\}$ are linearly independent because no nonzero element of a semisimple Lie algebra commutes with all its generators. Furthermore, applying the Jacobi identity to Eq.~(\ref{adjoint}) gives
\begin{equation}
 [\mathsf A_j,\mathsf A_k]=\sum_\ell f_{jk}^{\ell}\mathsf A_\ell .
 \label{recovery}
\end{equation}
That is, $\{\mathsf A_j\}$ acting on the parameter space obey the same commutation relations as the original observables $\{\hat x_j\}$. The underlying Lie algebra can therefore be recovered, up to isomorphism, by evaluating the matrix commutators of any basis of $\rot$. This completes the proof of Theorem~\ref{th:algebra}.

The reconstruction also admits a simple numerical criterion. Since $\dim\rot=n$, the $n^2$ unknown entries of $\mathsf A$ are subject to $n^2-n$ independent linear constraints. Once this number of independent constraints has been obtained from Eq.~(\ref{grad}), the reconstruction of $\rot$ is complete~\cite{SM}.




\emph{Which signs are fixed?---}Theorem~\ref{th:algebra} determines the Lie algebra up to isomorphism. However, the structure constants depend on the choice of basis. Although the characteristic function determines the space $\rot$, it remains unclear which particular basis $\{\mathsf A_j\}$ corresponds to the original observables $\{\hat x_j\}$. This raises a stronger question: To what extent does the characteristic function determine the structure constants $\{f_{jk}^{\ell}\}$ in the original measurement coordinates?

Call two systems \emph{statistically equivalent} if
\begin{equation}
 \varphi_1(\xi)=\varphi_2(\mathsf L\xi)\quad\text{for all }\xi\text{ near zero}.
 \label{match}
\end{equation}
Here $\mathsf L$ is a fixed invertible real matrix that accounts for a linear change of measurement coordinates. Since $\hat X_2(\mathsf L\xi)=\sum_k\xi_k(\sum_j\mathsf L_{jk}\hat x_j^{(2)})$,
the transformation $\mathsf L$ can always be absorbed into a redefinition of the observables of the second system. Thus, without loss of generality, we take $\mathsf L=\mathsf I$ in the following discussion.

By Theorem~\ref{th:algebra}, the two systems give the same $\rot$. Let $\mathsf A_j^{(1)}$ and $\mathsf A_j^{(2)}$ denote the generators associated with the corresponding observables of the two systems. Although they constitute two potentially different bases of $\rot$, the Jacobi identity imposes a strong constraint on their relation. For a simple Lie algebra, we show in the SM~\cite{SM} that $\mathsf A_j^{(2)}=\gamma \mathsf A_j^{(1)}$, $f_{jk}^{(2)\ell}=\gamma f_{jk}^{(1)\ell}$,
where $\gamma$ is a nonzero real constant. For a semisimple Lie algebra, the same result holds separately for each simple factor.

The magnitude of $\gamma$ can be determined by comparing the periods of the same transformation in Hilbert space and parameter space. Consider a generator $\hat X(\xi)$ whose unitary transformation induces a periodic rotation of the observables. By irreducibility, all observables return to their initial values if and only if $e^{-it\hat X(\xi)}$ is proportional to the identity. In terms of the eigenvalues $\lambda_\mu(\xi)$, this condition reads $t[\lambda_\mu(\xi)-\lambda_\nu(\xi)]\in2\pi\mathbb Z$, $\forall\,\mu,\nu$.
Since the two systems have identical eigenvalues, their fundamental periods must coincide. On the other hand, the corresponding rotations in parameter space are generated by $\mathsf A^{(1,2)}(\xi)=\sum_j\xi_j \mathsf A_j^{(1,2)}$. Then we have $e^{t\mathsf A^{(2)}(\xi)}=e^{\gamma t\mathsf A^{(1)}(\xi)}$, so that their fundamental periods satisfy $T_2=T_1/|\gamma|$. Consistency with $T_1=T_2$ requires $|\gamma|=1$. We therefore conclude that
\begin{equation}
 {f_{jk}^{(2)\ell}=\pm f_{jk}^{(1)\ell},}
 \label{sign}
\end{equation}
where the sign is common to all structure constants within each simple factor.

\emph{Reconstruction of the density operator.---}The inversion formula~(\ref{gu}) fixes the state for a given irreducible representation. Now given a characteristic function, we already know its possible structure constants. We then should move to discuss on the corresponding quantum states. 

For a simple algebra, transposing both the observables and $\hat\rho$ reverses all commutators while preserving $\varphi(\xi)$ and the eigenvalues of $\hat\rho$. Thus both signs are allowed. For a semisimple algebra, each simple factor acts on its own subsystem in $\mathcal H=\bigotimes_{\alpha=1}^r\mathcal H_\alpha$~\cite{Hall}. Let $\Gamma_S$ denote transposition on the factors in $S$ in a fixed product basis. For two spins, $(\hat X\otimes\hat Y)^{\Gamma_2}=\hat X\otimes\hat Y^\tp$ reverses only the commutators of the second spin.

After matching the signs of the structure constants, the two families of observables generate irreducible representations of the same simply connected compact Lie group $G$~\cite{Hall}. Since each characteristic function is a linear combination of the corresponding representation matrix elements, Schur's orthogonality relations lead to that the characteristic functions of inequivalent irreducible representations are orthogonal~\cite{SM},
\begin{equation}
 \int_\Omega\varphi_1^*(\xi)\varphi_2(\xi)\,\ud\mu(g(\xi))=0.
\end{equation}
For statistically equivalent systems, however, $\varphi_1=\varphi_2=\varphi$, so the integral reduces to $\int|\varphi|^2\,\ud\mu(g)$, which is strictly positive by continuity and normalization, $\varphi(\xi = 0)=1$. The two representations must therefore be unitarily equivalent. The inversion formula~(\ref{gu}) then implies that the same unitary transformation relates their density operators after the corresponding partial transpose. Finally we arrive at the following classification theorem.

\begin{theorem}[Statistical equivalence]\label{th:equiv}
Two systems satisfying the assumptions of Theorem~\ref{th:algebra} are statistically equivalent in the sense of Eq.~(\ref{match}) if and only if there exist a subset $S$ of the simple factors and a unitary $\hat W$ such that for all $\xi$,
\begin{align}
 \label{classify}
	\hat X_2(\mathsf A\xi)=\hat W\hat X_1^{\Gamma_S}(\xi)\hat W^\dagger, \quad \hat\rho_2=\hat W\hat\rho_1^{\Gamma_S}\hat W^\dagger.
\end{align}
In particular, the Hilbert spaces have the same dimension. Reversing the signs on $S$ is admissible if and only if $\hat\rho_1^{\Gamma_S}\geq0$.
\end{theorem}

The terms in $\hat X(\xi)$ acting on distinct subsystems commute, so the exponential factorizes. Thus $(e^{i\hat X(\xi)})^{\Gamma_S}=e^{i\hat X^{\Gamma_S}(\xi)}$, and $\Tr[\hat\rho^{\Gamma_S}e^{i\hat X^{\Gamma_S}(\xi)}]=\Tr[\hat\rho e^{i\hat X(\xi)}]$.
Since Eq.~(\ref{gu}) holds for any matrix~\cite{SM}, inversion yields $\hat\rho^{\Gamma_S}$ uniquely. Although partial transposition preserves Hermiticity and unit trace, it may violate positivity~\cite{Peres}. Consequently, a sign choice is physically admissible only if $\hat\rho^{\Gamma_S}$ is positive semidefinite.

In fact, a sign choice is admissible if and only if $\varphi$ is positive definite under the corresponding group multiplication. This can be tested directly from $\varphi$ near the origin~\cite{SM}. For a pure state, the signs on $S$ can be reversed independently of the others exactly when the state factorizes across $S|\bar S$. If the state is a product of $k$ blocks that cannot be factorized further, each block admits one independent sign, giving $N(\varphi)=2^k$ choices~\cite{SM}. For a genuinely multipartite entangled pure state, only the overall sign remains undetermined.

\emph{Adding position and momentum.---}We now extend the problem to a direct product with the Heisenberg group of $m$ canonical pairs~\cite{Folland}. Write the measurement coefficients as $\xi=(u,v,c,\xi_{f})$, so that
\begin{equation}
 \hat X(\xi)=u\cdot \hat Q+v\cdot \hat P+c\hat I+\hat X_{f}(\xi_{f}).
 \label{split}
\end{equation}
Here $[\hat Q_j,\hat P_k]=i\delta_{jk}\hat I$ and the finite system, denoted with subscript $f$, satisfies the assumptions of Theorem~\ref{th:algebra}. The state may entangle the two systems. Suppose the measurement directions are supplied in an arbitrary basis, so we do not know which coefficients describe position or momentum.

The distinction is visible in the spectra. A nonzero combination of position and momentum has no normalizable eigenstates, even after adding the finite observable. Let $D$ be the set of directions for which $\Phi_\rho(t\xi)$ agrees near zero with a finite sum of lines as in Eq.~(\ref{lines}). Even this local test rules out any canonical component~\cite{SM}. Each canonical pair removes two independent coefficients from $D$. Thus, for $n$ input coefficients,
\begin{equation}
 D=\{\xi:u=v=0\},\quad m=(n-\dim D)/2 .
 \label{count}
\end{equation}
The identity shifts all finite levels equally. After separating this shift~\cite{SM}, we recover the finite system's characteristic function in its reduced state.

Although the characteristic function determines the number of canonical pairs, it does not generally fix the magnitude of their commutators. To illustrate this ambiguity, consider a harmonic oscillator in a thermal state with mean occupation number $\bar n$. For the scaled observables $\hat x_1=\sqrt{\kappa}\hat Q$ and $\hat x_2=\sqrt{\kappa}\hat P$, satisfying $[\hat x_1,\hat x_2]=i\kappa\hat I$, the characteristic function reads $\varphi(u,v)=\exp[-\kappa(2\bar n+1)(u^2+v^2)/4]$
\cite{Weedbrook}. Clearly, the characteristic function depends on $\kappa$ and $\bar n$ only through their product $\kappa(2\bar n+1)$. A change in the commutation relation can therefore be compensated by a change in the thermal fluctuations. In particular, the vacuum state with $\kappa=1$ and a thermal state with $0<\kappa<1$ and $\bar n=(\kappa^{-1}-1)/2$ have identical characteristic functions. Thus, even complete knowledge of the characteristic function may fail to distinguish a pure state from a mixed state when the commutation relations are unknown.

This continuous ambiguity is removed once the canonical observables are specified. Suppose that the two systems share the same canonical operators and the same coefficient of $\hat I$, so that the transformation $\mathsf L$ acts only on the finite-dimensional subsystem. If their characteristic functions coincide for all values of the joint parameters, Gu's inversion formula extends Eq.~(\ref{classify}) to the full density operator, with the unitary transformation and partial transpose acting only on the finite-dimensional subsystem.

\emph{Scope and relation to AdS/CFT.---}Our results depend on which observables can be measured. For example, three observables on a qubit and three on a qutrit can give exactly the same $\Phi(\xi)=\cos|\xi|$, even though repeated commutators generate $\mathfrak{su}(2)$ and $\mathfrak{su}(3)$, respectively~\cite{SM}. The qutrit's third level has zero probability throughout the measured family. Revealing it requires an additional direction. Irreducibility also matters. An extra spin on which every observable acts as the identity would be invisible.

The preceding example suggests a more general notion of statistical equivalence in which the characteristic function of one system coincides with that of another when only a subset of its observables is probed,
\begin{equation}
 \varphi_L(\xi)=\left.\varphi_H(\xi,\eta)\right|_{\eta=0}.
 \label{restriction}
\end{equation}
Here $\xi$ and $\eta$ are the external parameters coupled to two sets of observables of the higher-dimensional system. Such an equivalence can hold even for systems with nonisomorphic Lie algebras and different Hilbert-space dimensions.

A similar restriction can be made explicit in the AdS/CFT correspondence~\cite{Maldacena,GKP,Witten}. The boundary source $J$ for a CFT operator fixes the asymptotic boundary data $\phi_{(0)}=J$ of the dual bulk field $\phi$. To compare with Eq.~(\ref{restriction}), we extend the bulk partition functional to $\mathcal Z_{\rm bulk}[J,K]$ by introducing an independent source $K$ in the interior. For a scalar field on a fixed Euclidean background, this amounts to inserting $\exp[\int_M \mathrm d^{d+1}X\,\sqrt{g}\,K(X)\phi(X)]$ in the bulk path integral over the spacetime $M$. At $K=0$ this insertion equals unity, while the boundary condition $\phi_{(0)}=J$ remains in force. The usual AdS/CFT relation therefore takes the form
\begin{equation}
 Z_{\rm CFT}[J]
 =\left.\mathcal Z_{\rm bulk}[J,K]\right|_{K=0}.
 \label{bulkrestriction}
\end{equation}
The restriction $(J,K)\mapsto(J,0)$ plays the same role as setting $\eta=0$ in Eq.~(\ref{restriction}). Equation~(\ref{bulkrestriction}) alone leaves the dependence on $K$ unspecified. What additional structure allows the restricted data to determine the full theory?

\paragraph*{Acknowledgments.}
Support from the National Natural Science Foundation of China (Grant No.\ 224B230) is gratefully acknowledged.


\paragraph*{AI use disclosure.}
ChatGPT (OpenAI) assisted with derivations, numerical checks, literature review, drafting, and figure preparation. All AI-generated content was reviewed and edited by the authors, who take full responsibility for the final content.

\end{document}


\title{Supplemental Material for\texorpdfstring{\\}{ }Algebraic Rigidity and Statistical Equivalence of Quantum Systems}
\author{Yu Su}
\email{suyupilemao@ustc.edu.cn}
\affiliation{  
 Department of Physics, University of Science and Technology of China, Hefei, Anhui 230026, China}

\author{Yao Wang}

\affiliation{  
Hefei National Research Center for Physical Sciences at the Microscale, University of Science and Technology of China, Hefei, Anhui 230026, China}

\begin{abstract}
This supplemental material provides the proofs of Theorems 1 and 2 in the main text, along with additional details on the reconstruction of the Lie algebra from spectral gradients and the compatibility of brackets in fixed coordinates. We also include a numerical example for the $\mathfrak{su}(3)$ case to illustrate the practical implementation of our theoretical results. The mathematical proof is organized with the help of ChatGPT (OpenAI).
\end{abstract}

\maketitle
\setcounter{secnumdepth}{3}

\section{Proof of Theorem 1}\label{dix}

\subsection{Recovering the distinct eigenvalues}

Consider $n$ linearly independent observables $\hat x_j$ acting on a $d$-level system. Each $\hat x_j$ is a $d\times d$ Hermitian matrix. For real coefficients $\xi=(\xi_1,\ldots,\xi_n)$, write
\[
 \hat X(\xi)=\sum_{j=1}^n\xi_j\hat x_j,\qquad
 \varphi(\xi)=\Tr[\hat\rho\,e^{i\hat X(\xi)}].
\]
We denote the space of measurement directions by $V$. Since the commutators close, $-i[\hat X(\xi),\hat X(\eta)]$ is another real linear combination of the same observables. We denote its coefficient vector by $[\xi,\eta]$, so that
\begin{equation}
 \hat X([\xi,\eta])=-i[\hat X(\xi),\hat X(\eta)] .
 \label{bracket}
\end{equation}
Throughout Secs.~\ref{dix}--\ref{admissible}, the measured observables span a compact semisimple Lie algebra and act irreducibly. We use the connected, simply connected compact group $G$ associated with this algebra~\cite{Hall}. Our sign convention for its unitary matrices is $U(\exp(-\xi))=e^{i\hat X(\xi)}$. We denote the distinct eigenvalues of $\hat X(\xi)$ by $\Sigma(\xi)$, counting each level once regardless of its degeneracy.

\begin{lemma}[Spectral recovery]\label{visible}
For any density operator $\hat\rho$, let $P_\lambda(\xi)$ project onto the level $\lambda$ of $\hat X(\xi)$. A level is visible if its probability $\Tr[\hat\rho P_\lambda(\xi)]$ is positive. Denote the visible levels by $S_{\hat\rho}(\xi)$. The full spectrum consists of all limits of visible levels along nearby directions. In other words, $\lambda$ is an eigenvalue of $\hat X(\xi)$ if and only if one can find directions and observed frequencies satisfying
\begin{equation}
 \xi_\nu\to\xi,\qquad \lambda_\nu\in S_{\hat\rho}(\xi_\nu),\qquad \lambda_\nu\to\lambda .
 \label{recover}
\end{equation}
In particular, knowledge of $\varphi$ near zero determines $\Sigma$ on $V$.
\end{lemma}

\begin{proof}
Continuity of the characteristic polynomial in $(\xi,\lambda)$ implies that every limit in Eq.~(\ref{recover}) is an eigenvalue. For the converse, fix $\lambda\in\Sigma(\xi)$ and put $P=P_\lambda(\xi)$. The function $w(g)=\Tr[\hat\rho U(g)PU(g)^\dagger]$ is nonnegative and real analytic on $G$. Schur's lemma and normalized Haar measure give
\begin{equation}
 \int_G w(g)\,\ud\mu(g)=\frac{\rank P}{d}>0 .
\end{equation}
A real analytic function on a connected group that vanishes near the identity must vanish everywhere. The positive average therefore guarantees rotations $U(g_\nu)$ arbitrarily close to the identity with $w(g_\nu)>0$. Closure under commutation gives $U(g_\nu)\hat X(\xi)U(g_\nu)^\dagger=\hat X(\xi_\nu)$ with $\xi_\nu\to\xi$. The rotated level has the same eigenvalue $\lambda$ and positive weight, which gives Eq.~(\ref{recover}) with $\lambda_\nu=\lambda$. The visible frequencies follow from $\varphi(t\xi)$ near $t=0$ because distinct exponentials are linearly independent on any open interval.
\end{proof}

\subsection{Projection onto the measured observables}

Following the main text, we collect the structure constants into real matrices $(\mathsf A_j)_{\ell k}=f_{jk}^{\ell}$. Thus $[\eta,\xi]=\sum_j\eta_j\mathsf A_j\xi$. We seek all real $n\times n$ matrices $\mathsf A$ whose continuous transformations preserve every level. We write
\begin{equation}
 \mathsf A\in\rot\quad\Longleftrightarrow\quad
 \Sigma(e^{s\mathsf A}\xi)=\Sigma(\xi)\quad\text{for all real }s\text{ and all directions }\xi.
 \label{rot}
\end{equation}

\begin{lemma}[Tangency]\label{tangency}
For each $\mathsf A\in\rot$ and each direction $\xi$, there are real coefficients $\eta_j(\xi)$ such that $\mathsf A\xi=\sum_j\eta_j(\xi)\mathsf A_j\xi$.
\end{lemma}

\begin{proof}
Fix $\xi$ and put $M=\hat X(\xi)$ and $N=\hat X(\mathsf A\xi)$. The eigenvalues of $M(s)=\hat X(e^{s\mathsf A}\xi)$ are independent of $s$. The projector onto each distinct level is
\begin{equation}
 P_\lambda(s)=\prod_{\nu\in\Sigma(\xi),\,\nu\ne\lambda}
 \frac{M(s)-\nu I}{\lambda-\nu}.
\end{equation}
Hence the differentiation in the main text is valid even at a degenerate level. It gives $P_\lambda(0)NP_\lambda(0)=0$, so Eq.~(12) of the main text supplies a Hermitian $\hat Y_\xi$ with $N=-i[\hat Y_\xi,M]$.

Separate $\hat Y_\xi=\hat Y_\parallel+\hat Y_\perp$, where $\hat Y_\parallel$ is a real linear combination of the $\hat x_j$ and $\Tr(\hat x_j\hat Y_\perp)=0$ for every $j$. By cyclicity of the trace,
\begin{equation}
 \Tr\!\left(\hat x_j\,(-i[\hat Y_\perp,M])\right)=\Tr\!\left(\hat Y_\perp\,(-i[M,\hat x_j])\right)=0.
\end{equation}
The last equality follows because $-i[M,\hat x_j]$ lies in the measured span. By the same closure property, $-i[\hat Y_\perp,M]=N+i[\hat Y_\parallel,M]$ also lies in that span. Being orthogonal to every $\hat x_j$, it must vanish. Consequently,
\begin{equation}
 \hat X(\mathsf A\xi)=-i[\hat Y_\parallel,\hat X(\xi)],\qquad \hat Y_\parallel=\sum_j\eta_j(\xi)\hat x_j .
\end{equation}
Comparing the coefficients of the linearly independent $\hat x_j$ proves the claim.
\end{proof}

\subsection{A single generator for all directions}

\begin{proposition}[Infinitesimal spectral symmetries]\label{adj}
Every $\mathsf A\in\rot$ can be written as $\mathsf A=\sum_j\eta_j\mathsf A_j$ with real coefficients independent of $\xi$. Hence $\dim\rot=n$, and $\varphi$ near zero determines the Lie algebra of the measured observables up to isomorphism.
\end{proposition}

\begin{proof}
A unitary rotation generated by $\sum_j\eta_j\hat x_j$ preserves every eigenvalue, so every real combination $\sum_j\eta_j\mathsf A_j$ belongs to $\rot$. For the converse, take $\mathsf A\in\rot$. To apply Dixmier's theorem, allow the coefficients $\xi_j$ in the Lie algebra to take complex values. Consider any polynomial $p(\xi)$ invariant under the corresponding adjoint rotations. Differentiating $p(e^{s\mathsf A_j}\xi)=p(\xi)$ at $s=0$ gives $\nabla p(\xi)\cdot\mathsf A_j\xi=0$. Lemma~\ref{tangency} then gives
\[
 \sum_{k=1}^n\frac{\partial p}{\partial\xi_k}(\mathsf A\xi)_k=0
\]
for every real $\xi$. This is a polynomial identity, so it also holds for complex $\xi$.

Dixmier's theorem for complex semisimple Lie algebras~\cite{Dixmier,Panyushev} now guarantees polynomial coefficients $h_j(\xi)$ such that
\begin{equation}
 \mathsf A\xi=\sum_{j=1}^n h_j(\xi)\mathsf A_j\xi .
\end{equation}
Only the constant terms $h_j(0)$ contribute to first order in $\xi$. Comparing the linear terms and taking real parts gives $\mathsf A=\sum_j\mathrm{Re}\,h_j(0)\mathsf A_j$. These $n$ matrices are linearly independent. Indeed, if $\sum_j\eta_j\mathsf A_j=0$, then $\sum_j\eta_j\hat x_j$ commutes with every generator and must vanish because a semisimple Lie algebra has zero center. Finally, the Jacobi identity gives $[\mathsf A_j,\mathsf A_k]=\sum_\ell f_{jk}^{\ell}\mathsf A_\ell$. Together with Lemma~\ref{visible}, this proves Theorem 1 of the main text.
\end{proof}

\section{Reconstruction from spectral gradients}\label{app:reconstruction}

\subsection{When do the gradient constraints suffice?}

Equation~(6) of the main text gives necessary conditions at each smooth level. We show that finitely many such conditions suffice, even if some levels have permanent degeneracies.

Under the hypotheses of Sec.~\ref{dix}, choose an open region $\mathcal O$ of measurement directions where the number of distinct levels takes its largest value $r$. Write $\lambda_1(\xi)<\cdots<\lambda_r(\xi)$ for its distinct eigenvalues. Each multiplicity is locally constant by continuity and maximality of $r$. A root of multiplicity $q$ of the characteristic polynomial is a simple root of its $(q-1)$st derivative in the spectral variable. The implicit function theorem therefore implies that the $\lambda_\mu$ are real analytic on $\mathcal O$.

Choose $N$ directions $\xi^{(1)},\ldots,\xi^{(N)}$ in this region and form the real $Nr\times n^2$ matrix
\begin{equation}
 M_{(\nu,\mu),(j,k)}
 =\partial_{\xi_j}\lambda_\mu(\xi^{(\nu)})\,\xi_k^{(\nu)} .
 \label{spectralrows}
\end{equation}
Stack the columns of $\mathsf A$ into a vector $\boldsymbol a$ of length $n^2$ and order the columns of $M$ accordingly. Each row of $M\boldsymbol a=0$ then expresses the vanishing of one level shift.

\begin{proposition}[Finite determination]\label{finitegrad}
Every generator in $\rot$ solves $M\boldsymbol a=0$. The criterion for recovering all generators without spurious solutions is
\begin{equation}
 \boxed{\rank M=n^2-n.}
 \label{ranktest}
\end{equation}
A finite sample attaining this rank exists in every such $\mathcal O$.
\end{proposition}

\begin{proof}
For every $\mathsf A\in\rot$ and $\xi\in\mathcal O$,
\begin{equation}
 0=\left.\frac{\ud}{\ud s}\lambda_\mu(e^{s\mathsf A}\xi)\right|_{s=0}
 =\sum_{j,k=1}^n \partial_{\xi_j}\lambda_\mu(\xi)\,\mathsf A_{jk}\xi_k .
 \label{gradconstraint}
\end{equation}
Thus $M\boldsymbol a=0$. The system has $n^2-\rank M$ independent solutions. Exactly $n$ of these are needed to span $\rot$ by Proposition~\ref{adj}, which proves Eq.~(\ref{ranktest}).

Conversely, suppose Eq.~(\ref{gradconstraint}) holds for every $\xi\in\mathcal O$ and every $\mu$. For any fixed complex number $z$ let $p_z(\xi)=\det[zI-\hat X(\xi)]$. Local constancy of multiplicities implies $\sum_j(\partial p_z/\partial\xi_j)(\mathsf A\xi)_j=0$ on $\mathcal O$. This is a polynomial identity in $\xi$, hence holds on $V$. It follows that $p_z(e^{s\mathsf A}\xi)$ is constant in $s$ for every $z$ and $\xi$, which implies $\mathsf A\in\rot$. The span of all rows in Eq.~(\ref{spectralrows}) thus has dimension $n^2-n$ and admits a finite basis drawn from those rows. Selecting the directions of these basis rows requires at most $n^2-n$ directions.
\end{proof}

This bound counts directions at which the exact gradients are known. Estimating a gradient from values of $\varphi$ requires additional measurements nearby. The multiplicities enter only in the proof.

\begin{example}[Spin one]
For $\hat X(\xi)=\boldsymbol\xi\cdot\boldsymbol J$ in the spin-one representation the spectrum is $\{0,\pm|\xi|\}$. Equation~(\ref{gradconstraint}) reduces to $\xi^\tp \mathsf A\xi=0$ for every $\xi\ne0$. Let $e_j$ denote the unit vector along axis $j$. The three axes $e_j$ and the three sums $e_j+e_k$ with $j<k$ fix the three diagonal and three off-diagonal entries of the symmetric part of $\mathsf A$ to zero. Thus $\rot=\{\mathsf A:\mathsf A^\tp=-\mathsf A\}=\mathfrak{so}(3)$.
\end{example}

\subsection{Numerical realization for \texorpdfstring{$\mathfrak{su}(3)$}{su(3)}}

\begin{figure}[tb]
\centering
\begin{tikzpicture}[x=0.101cm,y=0.405cm,font=\footnotesize]
\definecolor{specblue}{RGB}{21,72,134}
\definecolor{specorange}{RGB}{184,73,8}
\fill[specblue!6] (56.5,-8) rectangle (65,0.9);
\foreach \y in {0,-2,-4,-6,-8}{
 \draw[black!16] (0,\y) -- (65,\y);
 \node[left] at (0,\y) {$10^{\y}$};}
\foreach \x in {1,16,32,48,64}{
 \draw (\x,-8) -- ++(0,-0.16) node[below] {$\x$};}
\draw (0,0.9) -- (0,-8) -- (65,-8);
\node[rotate=90] at (-10,-3.55) {Singular value};
\node at (32.5,-9.85) {Index in descending order};
\draw[specorange,thick] plot coordinates {
(1,0.52320) (2,0.35951) (3,0.34858) (4,0.31404) (5,0.31035) (6,0.27997) (7,0.27280) (8,0.26640)
(9,0.24254) (10,0.23528) (11,0.22897) (12,0.21655) (13,0.20003) (14,0.18176) (15,0.17119) (16,0.15418)
(17,0.14157) (18,0.11709) (19,0.11266) (20,0.08989) (21,0.07423) (22,0.04225) (23,0.03879) (24,0.01274)
(25,0.00765) (26,-0.01536) (27,-0.02294) (28,-0.03146) (29,-0.07614) (30,-0.11482) (31,-0.15962) (32,-0.16343)
(33,-0.19544) (34,-0.20102) (35,-0.27085) (36,-0.29051) (37,-5.64027) (38,-5.69227) (39,-5.76428) (40,-5.88077)
(41,-6.08344) (42,-6.13873) (43,-6.27714) (44,-6.36980) (45,-6.44777) (46,-6.53127) (47,-6.60137) (48,-6.64832)
(49,-6.67579) (50,-6.72405) (51,-6.81630) (52,-6.85472) (53,-6.89356) (54,-6.93292) (55,-6.99179) (56,-7.00570)
(57,-7.04196) (58,-7.10483) (59,-7.16023) (60,-7.22427) (61,-7.29615) (62,-7.36797) (63,-7.51090) (64,-7.51762)
};
\draw[specblue,thick] plot[mark=*,mark size=.9pt] coordinates {
(1,0.37783) (2,0.27053) (3,0.25317) (4,0.25076) (5,0.24327) (6,0.23401) (7,0.20719) (8,0.19126)
(9,0.19082) (10,0.18666) (11,0.16999) (12,0.16734) (13,0.15223) (14,0.15092) (15,0.14083) (16,0.13824)
(17,0.13573) (18,0.12721) (19,0.12179) (20,0.11746) (21,0.09601) (22,0.08919) (23,0.08166) (24,0.07427)
(25,0.06764) (26,0.06586) (27,0.06230) (28,0.04701) (29,0.03025) (30,0.02379) (31,0.01350) (32,0.01093)
(33,-0.00439) (34,-0.00995) (35,-0.01730) (36,-0.03302) (37,-0.04654) (38,-0.05635) (39,-0.05828) (40,-0.06429)
(41,-0.07059) (42,-0.08330) (43,-0.10335) (44,-0.11202) (45,-0.13853) (46,-0.14385) (47,-0.15471) (48,-0.17686)
(49,-0.18843) (50,-0.22530) (51,-0.24439) (52,-0.25441) (53,-0.27542) (54,-0.28965) (55,-0.31143) (56,-0.40128)
(57,-5.48470) (58,-5.63342) (59,-5.92292) (60,-6.13381) (61,-6.22488) (62,-6.28631) (63,-6.34199) (64,-6.45133)
};
\node[specorange,anchor=west] at (1,-2.45) {Sum of squares};
\draw[specorange,->] (26,-2.45) -- (35.7,-2.45);
\node[specblue,anchor=west] at (1,-4.05) {Individual levels};
\draw[specblue,->] (27,-4.05) -- (55.7,-4.05);
\node[specblue] at (60.7,-2.25) {$8$};
\end{tikzpicture}
\caption{\label{fig:svd}Singular values of the reconstruction matrix for a three-level system in a single pure state, using 80 central directions and their finite-difference displacements. Using the individual eigenvalues in Eq.~(\ref{spectralrows}) gives a gap after the 56th singular value, leaving eight independent generators (blue). Using only the sum of squared eigenvalues gives a gap after the 36th, leaving 28 (orange). The small residual singular values arise from numerical frequency extraction and differentiation.}
\end{figure}
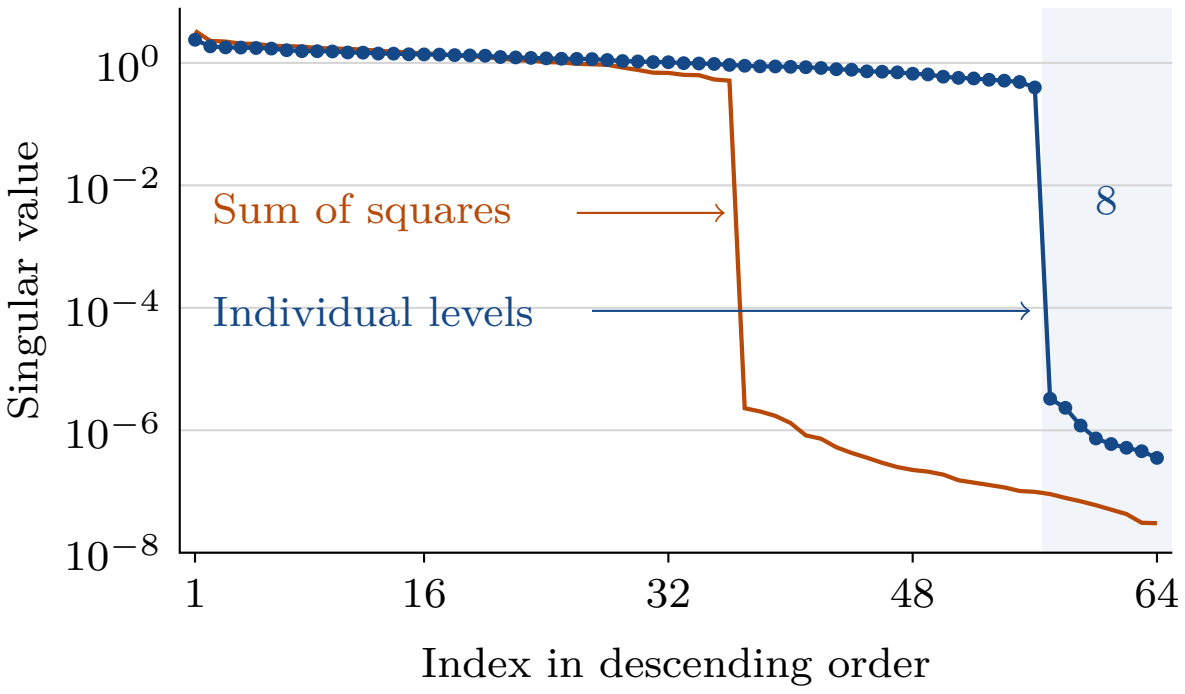

For a spin, preserving the squared length of $\xi$ preserves every level. Does one quadratic constraint per direction still suffice for a three-level system? Figure~\ref{fig:svd} compares the constraints obtained from the individual eigenvalues with those obtained from their sum of squares. We used $\hat x_j$ equal to the eight Gell-Mann matrices divided by two. In Julia 1.12.5 we initialized \texttt{MersenneTwister} with seed 247. We normalized a vector of three independent standard complex Gaussian entries to obtain a pure state, then normalized $N=80$ independent standard real Gaussian vectors in $\R^8$ to obtain $\xi^{(\nu)}$. We approximated each derivative in Eq.~(\ref{spectralrows}) by a centered difference at $\xi^{(\nu)}\pm h e_j$, where $h=10^{-4}$ and $e_j$ is the $j$th coordinate vector.

At each displaced point $\xi$ we used the six noiseless samples $f_\ell=\varphi(\ell\Delta t\,\xi)$, $0\leq\ell\leq5$, with $\Delta t=0.4$. For the matrix pencil method~\cite{HuaSarkar} define
\begin{equation}
 (H_0)_{jk}=f_{j+k},\qquad (H_1)_{jk}=f_{j+k+1},
 \label{spectralpencil}
\end{equation}
where $0\leq j,k\leq2$. Set $z_\mu=e^{i\Delta t\,\lambda_\mu(\xi)}$ and $B_{j\mu}=z_\mu^j$. The spectral expansion yields $H_0=B\operatorname{diag}(p_\mu)B^\tp$ and $H_1=B\operatorname{diag}(p_\mu z_\mu)B^\tp$. For distinct phases and nonzero weights the generalized eigenvalues of $(H_1,H_0)$ are precisely the $z_\mu$. Sorting $\arg(z_\mu)/\Delta t$ recovers the ordered levels under the conditions $|\lambda_\mu|\Delta t<\pi$ and no crossing over a difference step.

The $240\times64$ matrix $M$ had descending singular values $\sigma_{56}=0.397$ and $\sigma_{57}=3.28\times10^{-6}$ at the rank threshold. The orthogonal projector onto the span of its last eight right singular vectors differed in operator norm by $2.02\times10^{-6}$ from the reference projector obtained by stacking the columns of each of the eight exact generators $\mathsf A_j$ computed from the commutators.

For the orange curve we differentiated $\sum_\mu\lambda_\mu(\xi)^2$ by the same centered differences. The resulting $80\times64$ matrix had $\sigma_{36}=0.512$ and $\sigma_{37}=2.29\times10^{-6}$. At these nondegenerate points $\sum_\mu\lambda_\mu(\xi)^2=\Tr[\hat X(\xi)^2]=|\xi|^2/2$. Invariance of this quadratic form alone admits the full $28$-dimensional space of real skew-symmetric $8\times8$ matrices. The individual eigenvalue constraints reduce the dimension to eight. Proposition~\ref{finitegrad} assumes exact gradients. The numerical example concerns one noiseless realization and supplies no stability bound for weak lines or near-degeneracies.

\section{Compatible brackets in fixed coordinates}\label{scales}

Consider two systems of dimensions $d_1$ and $d_2$ satisfying the assumptions of Sec.~\ref{dix}. Each has $n$ measured observables. As in Eq.~(15) of the main text, we use an invertible real $n\times n$ matrix $\mathsf L$ to express the second system in the coordinates of the first. We abbreviate $\hat X_2(\mathsf L\xi)$ as $\hat X_2(\xi)$ until we restore the original coordinates at the end of Sec.~\ref{rep}. For system $i=1,2$, write
\[
 J_i(\xi)=\sum_j\xi_j\mathsf A_j^{(i)},\qquad
 J_i(\xi)\eta=[\xi,\eta]_i .
\]
Thus $J_i(\xi)$ is the matrix describing the infinitesimal rotation generated by $\hat X_i(\xi)$.

\begin{proposition}[Factorwise signs]\label{signs}
Suppose the two systems have the same distinct levels $\Sigma_1(\xi)=\Sigma_2(\xi)$ for every $\xi$. Separate the generators of the first system into $r$ mutually commuting simple factors. The same grouping applies to the second system. Each factor has one relative sign $\varepsilon_\alpha=\pm1$, so that
\begin{equation}
 [\xi,\eta]_2=\sum_{\alpha=1}^r\varepsilon_\alpha
 [\xi_\alpha,\eta_\alpha]_1 ,
 \label{sign}
\end{equation}
where $\xi_\alpha,\eta_\alpha$ denote the corresponding components.
\end{proposition}

\begin{proof}
By Proposition~\ref{adj}, the two sets of generators are bases of the same space $\rot$. Hence there is a unique invertible real matrix $T$ such that $J_2(\xi)=J_1(T\xi)$. For each $\mathsf A\in\rot$, the Jacobi identity gives $[\mathsf A,J_i(\xi)]=J_i(\mathsf A\xi)$. Substituting the expression for $J_2$ gives $J_1(\mathsf A T\xi)=J_1(T\mathsf A\xi)$. Linear independence of the generators implies $\mathsf A T=T\mathsf A$. Antisymmetry then gives
\begin{equation}
 T[\xi,\eta]_1=[T\xi,\eta]_1=[\xi,T\eta]_1 .
 \label{centroid}
\end{equation}
Every generator in a simple factor is a linear combination of commutators within that factor. Equation~(\ref{centroid}) therefore shows that $T$ cannot mix different factors, even if they are isomorphic.

Use the inner product $(\xi,\eta)_*=-\Tr[J_1(\xi)J_1(\eta)]$, which is positive definite for a compact semisimple algebra. Since $J_1(T\xi)=TJ_1(\xi)=J_1(\xi)T$, we have $(T\xi,\eta)_*=(\xi,T\eta)_*$. Thus $T$ has a complete set of real eigenvectors. Within one factor, all the rotations generated by $J_1(\eta)$ preserve each eigenspace of $T$. Two distinct eigenvalues would therefore split this factor into mutually commuting subalgebras, contrary to simplicity. Hence $T\xi_\alpha=\gamma_\alpha\xi_\alpha$ for every direction in factor $\alpha$, with a nonzero real constant $\gamma_\alpha$.

In each factor choose a nonzero direction $\xi$ such that $e^{tJ_1(\xi)}$ is periodic. Such directions exist because the compact group of rotations of each factor contains a circle subgroup~\cite{Hall}. A rotation returns every observable to its initial value precisely when the corresponding unitary commutes with all generators. By Schur's lemma this unitary can only be an overall phase. Thus, for some real $\theta$,
\begin{align}
 e^{tJ_i(\xi)}=I
 &\iff e^{-it\hat X_i(\xi)}=e^{i\theta}I \notag\\
 &\iff t(\lambda-\lambda')\in2\pi\mathbb Z
 \quad\text{for all }\lambda,\lambda'\in\Sigma_i(\xi).
 \label{return}
\end{align}
Since the level spacings coincide, the two systems have the same return times. Since $J_2(\xi)=\gamma_\alpha J_1(\xi)$, their least positive periods differ by a factor $1/|\gamma_\alpha|$. It follows that $|\gamma_\alpha|=1$, proving Eq.~(\ref{sign}).
\end{proof}

\subsection{Finding the brackets from the recovered matrices}

Choose any basis $\mathsf B_1,\ldots,\mathsf B_n$ of the recovered space $\rot$. To identify the matrices associated with the original measurement axes, write $J(\xi)=\sum_{a,j}c_{aj}\xi_j\mathsf B_a$. The real coefficients $c_{aj}$ satisfy the linear equations
\begin{align}
 J(\xi)\eta+J(\eta)\xi&=0,\notag\\
 [\mathsf B_a,J(\xi)]&=J(\mathsf B_a\xi).
 \label{intertwine}
\end{align}
It suffices to take $\xi$ and $\eta$ along the coordinate axes. The physical matrices $J_1(\xi)$ provide one solution. Every other solution has the form $J(\xi)=J_1(T\xi)$ for a real matrix $T$. The preceding argument through Eq.~(\ref{centroid}) and the diagonalization of $T$ remain valid even if $T$ is singular. Thus each solution rescales $J_1$ separately on each simple factor, possibly by zero. Conversely, every such rescaling satisfies Eq.~(\ref{intertwine}), giving $r$ independent solutions.

Choose a solution $J_0$ for which the coefficient matrix $(c_{aj})$ is invertible. Separate the recovered generators into simple factors. A direction $\xi$ belongs to factor $\alpha$ if $J_0(\xi)$ is a linear combination of that factor's generators. In each factor choose a direction for which $e^{tJ_0(\xi)}$ has least positive period $T_0$. Let $T_\Sigma$ be the first positive return time inferred from the level spacings in Eq.~(\ref{return}). The two possible normalizations on this factor are
\begin{equation}
 J_\pm(\xi)=\pm (T_0/T_\Sigma)J_0(\xi) .
\end{equation}
For any combination of these choices the candidate constants are $f_{jk}^{\ell}=[J(e_j)]_{\ell k}$. Section~\ref{admissible} tests which choices are compatible with a positive state.

\section{Proof of Theorem 2}\label{rep}

\subsection{Reversing the selected commutators}

\begin{lemma}[Partial transposition]\label{pt}
An irreducible unitary representation of $G=\prod_{\alpha=1}^r G_\alpha$ decomposes as a tensor product of irreducible representations of the factors. In a fixed product basis let $\Gamma_S$ denote transposition on the factors indexed by $S$. Then $\hat X^{\Gamma_S}$ is irreducible, its bracket is given by Eq.~(\ref{sign}) with $\varepsilon_\alpha=-1$ exactly on $S$, and for every matrix $C$,
\begin{equation}
 \Tr[C^{\Gamma_S}e^{i\hat X(\xi)^{\Gamma_S}}]
 =\Tr[C e^{i\hat X(\xi)}] .
 \label{preserve}
\end{equation}
\end{lemma}

\begin{proof}
First choose a basis that puts the matrices of $G_1$ into irreducible blocks. The other factors commute with $G_1$, so by Schur's lemma they can mix only equivalent blocks. Irreducibility of the full system then requires all blocks to be equivalent. Labeling the states by a basis index within a block and a copy index, we see that $G_1$ acts only on the first index and the remaining factors act only on the second. Repeating this argument gives the tensor product decomposition~\cite{Hall}.

Transposition on a local factor reverses its commutator and preserves irreducibility, since the transpose of a Hermitian generator is its complex conjugate. With identities on complementary factors implicit, $\hat X(\xi)=\sum_\alpha\hat X_\alpha(\xi_\alpha)$. Consequently
\begin{equation}
 (e^{i\hat X(\xi)})^{\Gamma_S}
 =\bigg(\bigotimes_\alpha e^{i\hat X_\alpha(\xi_\alpha)}\bigg)^{\Gamma_S}
 =e^{i\hat X(\xi)^{\Gamma_S}} .
 \label{partial}
\end{equation}
Equation~(\ref{preserve}) follows from $\Tr[B^{\Gamma_S}C^{\Gamma_S}]=\Tr[BC]$, verified on elementary tensors by linearity.
\end{proof}

\subsection{Uniqueness of the representation and state}

\begin{proof}[Proof of Theorem 2]
Suppose $\varphi_1(\xi)=\varphi_2(\xi)$ near zero in the common coordinates. Lemma~\ref{visible} and Proposition~\ref{signs} determine the set $S$ of reversed factors. By Lemma~\ref{pt}, the families $\hat X_1^{\Gamma_S}$ and $\hat X_2$ generate irreducible unitary representations $U_1$ and $U_2$ of the same simply connected compact group $G$. Put $C_1=\hat\rho_1^{\Gamma_S}$ and $C_2=\hat\rho_2$. Equation~(\ref{preserve}) and analyticity along each line imply
\begin{equation}
 \Tr[C_1U_1(g)]=\Tr[C_2U_2(g)]\qquad(g\in G),
\end{equation}
since every element of this compact connected group can be written as $g=\exp(-\xi)$~\cite{Hall}.

For any $d_1\times d_2$ matrix $B$, the average
\begin{equation}
 T_B=\int_G U_1(g)B U_2(g)^\dagger\,\ud\mu(g)
\end{equation}
satisfies $U_1(h)T_B=T_BU_2(h)$ for every $h$ by invariance of the Haar measure. If the representations were inequivalent, Schur's lemma would give $T_B=0$ for every $B$. Choosing $B=|a\rangle\langle b|$ and taking the matrix element $\langle j|T_B|k\rangle$ then gives
\[
 \int_G \langle j|U_1(g)|a\rangle\,\langle k|U_2(g)|b\rangle^*\,\ud\mu(g)=0 .
\]
Since $F_i(g)=\Tr[C_iU_i(g)]$ is a linear combination of such matrix elements, it would follow that
\begin{equation}
 \int_G F_1(g)^*F_2(g)\,\ud\mu(g)=0.
\end{equation}
But $F_1=F_2$, so the integrand is $|F_1(g)|^2$. Its integral is strictly positive because $F_1$ is continuous and equals one at the identity. Thus $d_1=d_2=d$ and $U_2=WU_1W^\dagger$ for a unitary $W$. Differentiation gives $\hat X_2=W\hat X_1^{\Gamma_S}W^\dagger$.

In a common basis with $U_1=U_2=U$, Schur's lemma gives $T_B=(\Tr B/d)I$. Taking $B=|a\rangle\langle b|$ as above gives Gu's inversion formula~\cite{Gu} for any $d\times d$ matrix $C$, even if $C$ is not positive,
\begin{equation}
 C=d\int_G\Tr[C U(g)]U(g)^\dagger\,\ud\mu(g).
 \label{gu}
\end{equation}
Hence $C_1=W^\dagger C_2W$, which implies $C_1\geq0$. Restoring the original coordinates of Eq.~(15) of the main text gives
\begin{align}
 \hat X_2(\mathsf L\xi)&=W\hat X_1(\xi)^{\Gamma_S}W^\dagger,\notag\\
 \hat\rho_2&=W\hat\rho_1^{\Gamma_S}W^\dagger .
\end{align} The converse follows from Eq.~(\ref{preserve}) and unitary invariance of the trace. Since $\Gamma_S$ preserves Hermiticity and trace, positivity is the sole additional condition for $C_1$ to be a density operator.
\end{proof}

\section{Physically admissible signs}\label{admissible}

\subsection{Local positive definiteness and admissible signs}\label{localpos}

Fix a realization $(\hat\rho,\hat X)$ and write $\varphi(\xi)=\Tr[\hat\rho e^{i\hat X(\xi)}]$. Let $S\subseteq\{1,\ldots,r\}$ index the simple factors whose brackets are reversed relative to this realization. Define
\begin{equation}
 U_S(\xi)=e^{i\hat X(\xi)^{\Gamma_S}}.
\end{equation}
In the convention of Sec.~\ref{dix}, the underlying group element is $\exp(-\xi)$. Write $\xi\star\eta$ for the local product determined by $\exp(-\xi)\exp(-\eta)=\exp(-(\xi\star\eta))$. Denote its restriction to factor $\alpha$ by $\star_\alpha$. Transposition reverses the order of multiplication, so
\begin{equation}
 (\xi\star_S\eta)_\alpha=
 \begin{cases}
 \eta_\alpha\star_\alpha\xi_\alpha,&\alpha\in S,\\
 \xi_\alpha\star_\alpha\eta_\alpha,&\alpha\notin S.
 \end{cases}
 \label{reversedproduct}
\end{equation}
Equivalently, the Baker--Campbell--Hausdorff expansion starts with
\begin{equation}
 \xi\star_S\eta=\xi+\eta-\tfrac12[\xi,\eta]_S+O((|\xi|+|\eta|)^3),
\end{equation}
where $[\cdot,\cdot]_S$ is the proposed bracket. The minus sign follows from the convention $\exp(-\xi)$. Thus each candidate bracket specifies the local product without requiring matrices for the observables.

By the tensor product decomposition in Lemma~\ref{pt}, $U_S(\xi)U_S(\eta)=U_S(\xi\star_S\eta)$ and $U_S(\xi)^\dagger=U_S(-\xi)$. Choose an open neighborhood $D$ of zero small enough that $(-\xi)\star_S\eta$ lies in the coordinate chart and the data domain for all $\xi,\eta\in D$.

\begin{proposition}[Local positivity criterion]\label{kernelcriterion}
For any such $D$, the following conditions are equivalent.
\begin{enumerate}
\item Reversing the brackets on $S$ is physically admissible.
\item $\hat\rho^{\Gamma_S}\geq0$.
\item For every $m\geq1$ and $\xi_1,\ldots,\xi_m\in D$, the matrix
\begin{equation}
 K^{(S)}_{jk}=\varphi\big((- \xi_j)\star_S\xi_k\big)
 \label{positivekernel}
\end{equation}
is positive semidefinite.
\end{enumerate}
\end{proposition}

\begin{proof}
The first two conditions are equivalent by Theorem 2 of the main text. For the third, Eq.~(\ref{preserve}) gives $K^{(S)}_{jk}=\Tr[\hat\rho^{\Gamma_S}U_S(\xi_j)^\dagger U_S(\xi_k)]$. For arbitrary complex coefficients $c_j$, set $\hat B=\sum_{j=1}^m c_jU_S(\xi_j)$. Then
\begin{equation}
 \sum_{j,k}c_j^*K^{(S)}_{jk}c_k
 =\Tr[\hat\rho^{\Gamma_S}\hat B^\dagger\hat B].
 \label{positiveform}
\end{equation}
Thus positivity of $\hat\rho^{\Gamma_S}$ implies Gu's positive-definiteness condition~\cite{Gu} on $D$.

Conversely, every $d\times d$ matrix is a linear combination of the $U_S(\xi)$ with $\xi$ in $D$. Indeed, if $C$ is orthogonal to this span in the Hilbert--Schmidt inner product, $\Tr[C^\dagger U_S(\xi)]$ vanishes on $D$. Analyticity along each line extends this identity to every $\xi$. Since these rotations cover the group, Eq.~(\ref{gu}) applied to $C^\dagger$ gives $C=0$. Consequently, for any vector $\psi$ and any unit vector $\chi$, one may choose $\hat B=|\chi\rangle\langle\psi|$ in Eq.~(\ref{positiveform}). The third condition then implies $\langle\psi|\hat\rho^{\Gamma_S}|\psi\rangle\geq0$ for all $\psi$.
\end{proof}

In particular, if a sign choice fails, some matrix in Eq.~(\ref{positivekernel}) of size at most $d^2$ detects the failure. Indeed, one can choose a basis of $d^2$ matrices from $U_S(D)$ in the preceding proof.

\subsection{Pure states and the number of sign choices}\label{pureblocks}

Let $\bar S$ be the complement of $S$. A product decomposition of a pure state is a partition of the simple factors into blocks $B_1,\ldots,B_k$ such that $|\psi\rangle=\bigotimes_{b=1}^k|\psi_b\rangle$, with $|\psi_b\rangle\in\bigotimes_{\alpha\in B_b}\mathcal H_\alpha$. Call the decomposition finest if no block admits a further nontrivial product decomposition.

\begin{proposition}[Pure-state sign choices]\label{purecriterion}
For $\hat\rho=|\psi\rangle\langle\psi|$, a subset $S$ is admissible if and only if $|\psi\rangle$ factorizes across $S|\bar S$. Equivalently, $S$ must be a union of blocks of the finest product decomposition. The number of admissible sign assignments in fixed coordinates is
\begin{equation}
 N(\varphi)=2^k .
 \label{signcount}
\end{equation}
\end{proposition}

\begin{proof}
Write the Schmidt decomposition across $S|\bar S$ as $|\psi\rangle=\sum_{i=1}^q s_i|i\rangle_S|i\rangle_{\bar S}$, with $s_i>0$. Local basis changes conjugate the partial transpose by a unitary, so its spectrum may be computed in these bases~\cite{Peres}. Each $|ii\rangle$ has eigenvalue $s_i^2$. For $i<j$, the restriction of $\hat\rho^{\Gamma_S}$ to the ordered pair $|ij\rangle,|ji\rangle$ is
\begin{equation}
 \begin{pmatrix}0&s_i s_j\\s_i s_j&0\end{pmatrix},
\end{equation}
with eigenvalues $\pm s_i s_j$. The remaining eigenvalues vanish. Hence positivity is equivalent to $q=1$, including the trivial cuts.

For a product of blocks, the reduced density operator on $S$ is the tensor product of the reductions on $S\cap B_b$. Its rank is the product of their ranks. Each rank equals one for an uncut block and exceeds one for a split block by indecomposability. Thus $q=1$ exactly when $S$ is a union of whole blocks. This also proves uniqueness of the finest partition, since its blocks are precisely the minimal nonempty admissible subsets. Each block contributes two independent sign choices, proving Eq.~(\ref{signcount}).
\end{proof}

\section{Direct products with a Heisenberg group}\label{canon}

\subsection{Counting canonical pairs from local data}

Consider $m$ canonical pairs with $[Q_j,P_k]=i\delta_{jk}I$ in the Schr\"odinger representation, together with a $d$-level system. We denote their Hilbert spaces by $\mathcal H_H$ and $\mathcal H_{\mathrm f}$, respectively. On $\mathcal H_H\otimes\mathcal H_{\mathrm f}$ the measured observable is
\begin{equation}
 \hat X(\xi)=u\cdot Q+v\cdot P+cI+\hat X_{\mathrm f}(\xi_{\mathrm f}),
 \label{split}
\end{equation}
where $u$ and $v$ are real $m$-component vectors, $c$ is a real number, and $\hat X_{\mathrm f}$ satisfies the assumptions of Sec.~\ref{dix}. Identity operators on the other subsystem are implicit. We use the self-adjoint closures obtained from smooth, rapidly decreasing wave functions with rapidly decreasing derivatives in each of the $d$ components. The original measurement coordinates need not identify the separate contributions to $\xi=(u,v,c,\xi_{\mathrm f})$. We allow any joint density operator $\hat\rho$, including entangled states.

\begin{lemma}[Local criterion for finite support]\label{filterlemma}
Let $\nu$ be the probability distribution of a real measurement outcome $x$. If its characteristic function agrees on a neighborhood of zero with $\sum_{j=1}^r p_j e^{it\lambda_j}$ for distinct real $\lambda_j$, $p_j>0$ and $\sum_jp_j=1$, then the only possible outcomes are $\lambda_j$, with probabilities $p_j$.
\end{lemma}

\begin{proof}
For $h>0$ define the nonnegative trigonometric polynomial
\begin{equation}
 F_h(x)=\prod_{j=1}^r|e^{ih(x-\lambda_j)}-1|^2 .
 \label{filter}
\end{equation}
Its integral against $\nu$ depends only on the characteristic function at $kh$, $|k|\leq r$. For all sufficiently small $h$ this integral equals $\sum_jp_jF_h(\lambda_j)=0$. By continuity and nonnegativity, any point where $F_h>0$ has a neighborhood of zero probability. Given $x\notin\{\lambda_1,\ldots,\lambda_r\}$, choose such an $h$ with $0<|h(x-\lambda_j)|<2\pi$ for every $j$. Then $F_h(x)>0$, so $x$ lies outside the support of the distribution. Linear independence of the exponentials determines the masses.
\end{proof}

\begin{proposition}[Identifying the finite system]\label{finite}
Let $D$ be the set of directions $\xi$ for which $\varphi(t\xi)$ near $t=0$ is a sum of finitely many spectral lines as in Lemma~\ref{filterlemma}. Then
\begin{equation}
 D=\{\xi:u=v=0\},\qquad 2m=\dim V-\dim D .
 \label{count}
\end{equation}
Knowledge of $\varphi$ near zero also determines the direction corresponding to the identity, the shift $c$ for every direction in $D$, and the directions that probe only the finite system, $V_{\mathrm f}=\{\xi\in D:c=0\}$.
\end{proposition}

\begin{proof}
For $u=v=0$ the spectral measure of $\hat X(\xi)$ has finite support. Otherwise choose $U_s=e^{-isP_j/u_j}$ if $u_j\ne0$, or $U_s=e^{isQ_j/v_j}$ if $v_j\ne0$. The Weyl relations give
\begin{equation}
 U_s^\dagger\hat X(\xi)U_s=\hat X(\xi)+sI .
 \label{disp}
\end{equation}
If $|\psi\rangle$ were a normalized eigenstate with eigenvalue $\lambda$, then $U_s|\psi\rangle$ would have eigenvalue $\lambda+s$. Orthogonality would give $\langle\psi|U_s|\psi\rangle=0$ for every $s\ne0$, although this overlap must approach one as $s\to0$. Thus there are no normalizable eigenstates, and no individual outcome can have nonzero probability. Lemma~\ref{filterlemma} yields Eq.~(\ref{count}).

Set $\sigma=\Tr_{\mathcal H_H}\hat\rho$. On $D$,
\begin{equation}
 \varphi(0,0,c,\xi_{\mathrm f})
 =e^{ic}\Tr[\sigma e^{i\hat X_{\mathrm f}(\xi_{\mathrm f})}].
 \label{marginal}
\end{equation}
The proof of Lemma~\ref{visible} applies to $cI+\hat X_{\mathrm f}(\xi_{\mathrm f})$ at fixed $c$. Thus all distinct eigenvalues on $D$ are determined. Since a semisimple algebra is spanned by commutators, $\hat X_{\mathrm f}(\xi_{\mathrm f})$ is traceless. Linear independence of the finite observables then implies that the only directions proportional to the identity are those $\xi\in D$ with a single distinct eigenvalue. Its value is $c$.

Define $\rot_D$ by Eq.~(\ref{rot}) on $D$ using the recovered spectra. We can recover the finite directions by taking all real linear combinations of the infinitesimal changes $\mathsf A\xi$,
\begin{equation}
 V_{\mathrm f}=\mathrm{span}\,\{\,\mathsf A\xi\mid\mathsf A\in\rot_D,\ \xi\in D\,\}.
 \label{velocity}
\end{equation}
Along any curve $e^{s\mathsf A}\xi$ with $\mathsf A\in\rot_D$, each spectral projector of the finite matrix is a polynomial in that matrix with coefficients fixed by its distinct eigenvalues. Its trace is continuous and integer valued, so the multiplicities are constant. Hence the trace $dc$ is constant and every $\mathsf A\xi$ has zero scalar component. Conversely, conjugation by $e^{-is\hat X_{\mathrm f}(\eta)}$ leaves $cI$ unchanged and rotates the finite observables without changing their levels. The resulting infinitesimal changes are $-i[\hat X_{\mathrm f}(\eta),\hat X_{\mathrm f}(\xi_{\mathrm f})]$. They span the finite observables because a semisimple algebra is spanned by its commutators. This proves Eq.~(\ref{velocity}). Every direction in $D$ now splits uniquely into a finite part and an identity part. The single level of the latter gives $c$.
\end{proof}

Setting $c=0$ in Eq.~(\ref{marginal}) now gives the finite characteristic function in the reduced state $\sigma$. This step uses only data near zero. It leaves the scale of the canonical commutators undetermined, as illustrated by the thermal oscillator in the main text.

\subsection{Joint states with fixed canonical observables}

We now assume that the canonical observables are known and use the characteristic function for all canonical displacements. We use the fact that the Weyl characteristic function at all displacements uniquely determines an operator. No analyticity assumption is needed.

\begin{proposition}[Fixed canonical representation]\label{joint}
Suppose two families of the form~(\ref{split}) have identical canonical and scalar coordinates and their finite coordinates are related by a fixed invertible real matrix. For arbitrary joint density operators $\hat\rho_1,\hat\rho_2$, their characteristic functions coincide on all of $V$ if and only if there are $S$ and a unitary $W$ between the finite spaces such that
\begin{align}
 \hat X_{2,\mathrm f}(\xi_{\mathrm f})
 &=W\hat X_{1,\mathrm f}(\xi_{\mathrm f})^{\Gamma_S}W^\dagger ,
 \notag\\
 \hat\rho_2&=(I_H\otimes W)\hat\rho_1^{\Gamma_S}(I_H\otimes W^\dagger).
 \label{jointmatch}
\end{align}
Here $\Gamma_S$ acts trivially on $\mathcal H_H$.
\end{proposition}

\begin{proof}
Restriction to $V_{\mathrm f}$ and Theorem 2 of the main text yield the first identity. Let $C$ denote the right-hand side of the second. Partial transposition on finite factors preserves the trace class. Equation~(\ref{partial}) and trace duality imply that $B=C-\hat\rho_2$ satisfies
\begin{equation}
 \Tr[B(e^{i(u\cdot Q+v\cdot P)}\otimes U_2(g))]=0
\end{equation}
for every $u,v$ and every element $g$ of the finite factor's simply connected compact group. For fixed $u,v$, Eq.~(\ref{gu}) gives $\Tr_{\mathcal H_H}[B(e^{i(u\cdot Q+v\cdot P)}\otimes I)]=0$. Thus each trace-class matrix block of $B$ in a finite orthonormal basis has identically vanishing Weyl transform. Injectivity of this transform~\cite{Gu,Folland} implies $B=0$. The converse follows from Eq.~(\ref{partial}).
\end{proof}

\begin{example}[Positivity of the joint partial transpose]
For one oscillator and one spin of angular momentum one, put
\begin{equation}
 |\Psi\rangle=\frac{|0\rangle_H|1,0\rangle+|1\rangle_H|1,1\rangle}{\sqrt{2}} .
\end{equation}
The reduced spin state is invariant under transposition in the $J_z$ basis. The partial transpose of $|\Psi\rangle\langle\Psi|$ on the spin has an invariant subspace spanned by $|0\rangle_H|1,1\rangle$ and $|1\rangle_H|1,0\rangle$, on which its matrix is $\sigma_x/2$. Its eigenvalue $-1/2$ excludes reversal of the spin bracket with the canonical family fixed.
\end{example}

\section{Restricted measurements}\label{counter}

Equation~(21) of the main text compares a complete family with a restriction of a larger one. In the example below, let $\hat X_3(\xi)$ denote the measured part of a qutrit family. Complete its three generators to a basis of the traceless Hermitian matrices by adjoining five matrices $Y_a$. Then
\begin{equation}
 \varphi_H(\xi,\eta)=\langle 1|\exp\!\left[i\hat X_3(\xi)
 +i\sum_{a=1}^5\eta_a Y_a\right]|1\rangle .
\end{equation}
We show that $\varphi_H(\xi,0)$ coincides with a qubit characteristic function $\varphi_L(\xi)$, and identify a single additional direction that distinguishes the two systems.

\subsection{A qubit and a qutrit with identical measurement statistics}

\begin{proposition}[Restricted families]\label{restricted}
There exist irreducible triples of Hermitian matrices in dimensions two and three with identical characteristic functions in suitable states. Under repeated commutation with the convention of Eq.~(\ref{bracket}), the two triples generate $\mathfrak{su}(2)$ and $\mathfrak{su}(3)$, respectively.
\end{proposition}

\begin{proof}
Take $\hat\rho_2=I_2/2$ and $\hat\rho_3=|1\rangle\langle1|$, with $|1\rangle$ the first basis state of the three-level system. For $\xi\in\R^3$ define
\begin{align}
 \hat X_2(\xi)&=\xi_1\sigma_x+\xi_2\sigma_y+\xi_3\sigma_z,\notag\\
 \hat X_3(\xi)&=\begin{pmatrix}
 0&\xi_1-i\xi_2&\xi_3\\ \xi_1+i\xi_2&0&0\\ \xi_3&0&0
 \end{pmatrix}.
 \label{three}
\end{align}
Set $r=|\xi|$. The first matrix is traceless and squares to $r^2I_2$. The second satisfies $\langle1|\hat X_3(\xi)|1\rangle=0$ and $\hat X_3(\xi)^2|1\rangle=r^2|1\rangle$. The exponential series gives
\begin{equation}
 \Tr[\hat\rho_2e^{i\hat X_2(\xi)}]=\Tr[\hat\rho_3e^{i\hat X_3(\xi)}]=\cos r .
 \label{same}
\end{equation}

The Pauli matrices span the traceless Hermitian $2\times2$ matrices. Write $E_{jk}=|j\rangle\langle k|$, $C_{jk}=E_{jk}+E_{kj}$ and $D_{jk}=-i(E_{jk}-E_{kj})$ for $j<k$. The second triple consists of $C_{12},D_{12},C_{13}$. Successive brackets yield nonzero multiples of $E_{11}-E_{22}$, $D_{13}$, $E_{11}-E_{33}$, $C_{23}$ and $D_{23}$. These eight matrices span the traceless Hermitian $3\times3$ matrices. Both generated algebras act irreducibly.
\end{proof}

\subsection{Why nearby measured directions miss the third level}

For $\xi\ne0$, the spectrum of $\hat X_3(\xi)$ is $\{-r,0,r\}$. A normalized zero eigenvector is
\begin{equation}
 |\psi_0(\xi)\rangle=\frac{1}{r}\begin{pmatrix}0\\ \xi_3\\ -(\xi_1-i\xi_2)\end{pmatrix}.
 \label{dark}
\end{equation}
Since $\langle1|\psi_0(\xi)\rangle=0$ for every $\xi\ne0$, the set of limits in Eq.~(\ref{recover}) is $\{-r,r\}$ at every nonzero $\xi$. The rotations used in Lemma~\ref{visible} can take the observable outside the measured span. For instance, a missing direction can be exhibited by setting $M_\theta=\cos\theta\,C_{13}+\sin\theta\,C_{23}$. Its spectrum is $\{-1,0,1\}$ and its zero eigenvector is $\sin\theta|1\rangle-\cos\theta|2\rangle$. Thus
\begin{equation}
 \langle1|e^{itM_\theta}|1\rangle
 =\sin^2\theta+\cos^2\theta\cos t.
 \label{reveal}
\end{equation}
For $\sin\theta\ne0$ this matrix lies outside the measured span. Choosing $Y_1=C_{23}$ therefore makes the zero-frequency line visible for arbitrarily small nonzero tilts. In contrast, every nonzero qubit direction in Eq.~(\ref{three}) has only two lines. 

The ordered moments also differ. With $B_j=\partial_{\xi_1}\hat X_j$ and $C_j=\partial_{\xi_2}\hat X_j$, one has $\Tr(\hat\rho_2B_2C_2)=0$ and $\Tr(\hat\rho_3B_3C_3)=i$.